\documentclass[reprint,aps,pra,superscriptaddress,floatfix]{revtex4-2}

\usepackage{graphicx}
\usepackage{amsmath}
\usepackage{amssymb}
\usepackage{bm}
\usepackage[colorlinks=true,linkcolor=blue,citecolor=blue,urlcolor=blue]{hyperref}

\DeclareMathOperator{\erfc}{erfc}
\DeclareMathOperator{\erfcx}{erfcx}

\begin{document}

\title{Quantitative time-of-flight cascade \texorpdfstring{$\gamma$}{gamma}-ray imaging of \texorpdfstring{$^{225}\mathrm{Ac}$}{225Ac} on a 148-cm long-axial-field-of-view PET: a Monte Carlo feasibility study with 3D rotational-hyperboloid reconstruction}

\author{Xiangxi Meng}
\email{mengxiangxi@pku.edu.cn}
\affiliation{Department of Nuclear Medicine, Peking University Cancer Hospital \& Institute, Beijing 100142, China}

\author{Xin Zhao}
\affiliation{Institute of Medical Technology, Peking University Health Science Center, Peking University, Beijing 100191, China}

\author{Zhengkun Dong}
\author{Zhao Wang}
\affiliation{Department of Biomedical Engineering, College of Future Technology, Peking University, Beijing 100871, China}

\author{Hui Liu}
\affiliation{United Imaging Healthcare, Shanghai 201807, China}

\author{Zhaoheng Xie}
\affiliation{Institute of Medical Technology, Peking University Health Science Center, Peking University, Beijing 100191, China}

\date{\today}

\begin{abstract}
Targeted $\alpha$-particle therapy with $^{225}\mathrm{Ac}$ ($T_{1/2}=9.92\;\mathrm{d}$) delivers potent antitumor efficacy, yet direct post-therapy dosimetry remains severely constrained by low administered activities ($4\text{--}20\;\mathrm{MBq}$) and the absence of $\beta^+$ emission. Time-of-flight cascade $\gamma$-ray imaging (TOF-CGI) exploits the quasi-simultaneous $465.14$ and $1567.08\;\mathrm{keV}$ $\gamma$-ray cascade of $^{209}\mathrm{Tl}\to{}^{209}\mathrm{Pb}^*$ ($2.09\%$ branch, $0.33\;\mathrm{ps}$ intermediate-state half-life) on ring PET detectors, but standard-axial-field-of-view clinical scanners offer limited sensitivity ($76.6\;\mathrm{cps/MBq}$) and lack quantitative physical corrections for non-collinear cascade coincidences. Here we establish an end-to-end OpenGATE~10.1.1 Monte Carlo simulation and three-dimensional (3D) rotational-hyperboloid list-mode ordered-subsets expectation-maximization (OSEM) reconstruction framework on a $148.2\;\mathrm{cm}$ long-axial-field-of-view (LAFOV) total-body TOF-PET architecture comprising $411{,}264$ $\mathrm{Lu}_{1.8}\mathrm{Y}_{0.2}\mathrm{SiO}_5$ crystals with $50\;\mathrm{keV}$-triggered $576$-crystal block summation. Each coincidence constrains the decay location to one sheet of a two-sheeted 3D rotational hyperboloid with depth-of-interaction-compensated crystal foci, coupled with an overflow-free exponentially modified Gaussian timing kernel, exact dual-energy endpoint attenuation, 3D solid-angle sensitivity, six-class delayed-window randoms, model-based Klein--Nishina single scatter, and residual 3D point-spread function modeling, accelerated by dual-GPU Triton ray-traversal and fused $4\times 4\times 4$ tile kernels ($120\times$ operator speedup, $10^{-8}$ relative error versus double-precision reference). Across seven phantom studies, the system achieves a central coincidence sensitivity of $862.60\;\mathrm{cps/MBq}$ ($4.127\%$ per $^{209}\mathrm{Tl}$ decay), a coincidence timing resolution of $190.17\;\mathrm{ps}$, a central spatial resolution of $13.09\times 13.01\times 16.00\;\mathrm{mm}$ full width at half maximum, dynamic-range linearity with $R^2=0.9997$ ($0.34\text{--}44\;\mathrm{kBq}$), $18/18$ off-center air and $20\;\mathrm{cm}$-water count-transfer ratios within $\pm 5\%$ ($95\%$ confidence intervals), a $64.80\%$ contrast recovery coefficient for a $60\;\mathrm{mm}$ NEMA hot sphere, and a $+2.52\%$ whole-body activity bias in an anthropomorphic XCAT prostate-specific membrane antigen phantom. These simulation results demonstrate the feasibility and quantitative performance of $^{225}\mathrm{Ac}$ TOF-CGI on high-TOF LAFOV PET platforms.
\end{abstract}

\maketitle

\section{Introduction}
\label{sec:intro}

Targeted $\alpha$-particle therapy (TAT) with $^{225}\mathrm{Ac}$ ($T_{1/2}=9.92\;\mathrm{d}$), which emits four high-linear-energy-transfer $\alpha$-particles per parent decay, has achieved substantial clinical responses in metastatic castration-resistant prostate cancer (mCRPC) and other malignancies refractory to $\beta^-$-emitting radioligands~\cite{Kratochwil2016JNM,Kratochwil2017JNM,Sgouros2020NRDD,Sathekge2024LancetOncol,Bidkar2024Theranostics}. Nevertheless, dose-limiting toxicities in normal organs---most notably severe xerostomia in the salivary glands and delayed nephrotoxicity exacerbated by recoil-induced release and renal translocation of $^{213}\mathrm{Bi}$ progeny---create a pressing clinical need for patient-specific three-dimensional (3D) activity quantification and absorbed-dose verification~\cite{Kratochwil2017JNM,Liubchenko2024EJNMMI,Wurzer2025JNM}. Because clinical $^{225}\mathrm{Ac}$ regimens administer only $4\text{--}20\;\mathrm{MBq}$ ($\sim 100\;\mathrm{kBq/kg}$) and the $^{225}\mathrm{Ac}$ decay chain contains no $\beta^+$ emitters, \textit{in vivo} biodistribution has remained a dosimetric ``black box''~\cite{Sgouros2021EJNMMI}. Current clinical imaging relies on quantitative SPECT/CT of the $218.0\;\mathrm{keV}$ $\gamma$-emission from $^{221}\mathrm{Fr}$ and the $440.45\;\mathrm{keV}$ $\gamma$-emission from $^{213}\mathrm{Bi}$~\cite{Benabdallah2021Theranostics,Delker2023EJNMMI,Liubchenko2024EJNMMI,Tulik2024EJNMMIPhys,Zhang2025EJNMMIPhys,Du2026MedPhys}. Mechanical collimation, however, restricts geometric efficiency to the $10^{-4}\text{--}10^{-3}$ regime (a few tens of $\mathrm{cps/MBq}$) with coarse spatial resolution ($>15\text{--}25\;\mathrm{mm}$), septal penetration from high-energy emissions, and severe Poisson noise amplification under energy-window scatter subtraction~\cite{Benabdallah2021Theranostics,Liubchenko2025EJNMMIPhys}. Collimatorless cadmium-zinc-telluride Compton and proximity cameras have been investigated to raise local efficiency~\cite{Caravaca2022TRPMS,Song2026TNS}, yet they lack whole-body coverage and broad clinical availability.

Recently, Caravaca \textit{et al.}~\cite{Caravaca2026JNM} demonstrated a new collimatorless approach---time-of-flight cascade $\gamma$-ray imaging (TOF-CGI)---that images $^{225}\mathrm{Ac}$ directly on a ring TOF-PET scanner by exploiting quasi-simultaneous nuclear cascade transitions~\cite{Chiang2020SciRep,Liu2021PMB}. Within the $^{225}\mathrm{Ac}$ decay chain, $^{213}\mathrm{Bi}$ undergoes a $2.09\%$ $\alpha$-branch to $^{209}\mathrm{Tl}$ ($T_{1/2}=2.16\;\mathrm{min}$), whose $\beta^-$ decay populates excited states of $^{209}\mathrm{Pb}$~\cite{Suliman2013ARI,Chen2015NDS}. De-excitation from the $1/2^+$ state at $2032.2\;\mathrm{keV}$ emits a $465.14\;\mathrm{keV}$ $\gamma$-ray ($96.9\%$ intensity) to the $5/2^+$ intermediate level at $1567.08\;\mathrm{keV}$, which has a half-life of only $0.33\;\mathrm{ps}$ before emitting a $1567.08\;\mathrm{keV}$ $\gamma$-ray to the $9/2^+$ ground state~\cite{Chen2015NDS}. Because the $0.33\;\mathrm{ps}$ intermediate lifetime is nearly three orders of magnitude shorter than modern PET timing resolution ($\sim 190\;\mathrm{ps}$) while the two cascade photons are emitted without $180^\circ$ collinearity, their measured arrival-time difference $\Delta t = t_2 - t_1$ between two detector elements constrains the emission vertex to one sheet of a two-sheeted 3D rotational hyperboloid rather than a straight line of response (LOR)~\cite{Chiang2020SciRep,Caravaca2026JNM}. By lowering silicon photomultiplier (SiPM) gain to extend the energy dynamic range to $2000\;\mathrm{keV}$ and applying asymmetric dual energy windows ($[440,554]\;\mathrm{keV}$ and $>1467\;\mathrm{keV}$) to reject $^{213}\mathrm{Bi}$ $440.45\;\mathrm{keV}$ self-coincidences and single-photon Compton cross-talk, Caravaca \textit{et al.}~\cite{Caravaca2026JNM} achieved experimental $^{225}\mathrm{Ac}$ imaging on a $26.3\;\mathrm{cm}$ standard-axial-field-of-view (SAFOV) clinical PET scanner.

Despite establishing experimental proof of principle, SAFOV TOF-CGI yielded a central coincidence sensitivity of $76.6\;\mathrm{cps/MBq}$~\cite{Caravaca2026JNM}, leaving photon statistics as the primary barrier to quantitative whole-body imaging at $4\text{--}20\;\mathrm{MBq}$ therapeutic activities. Crucially, whereas collinear $511\;\mathrm{keV}$ annihilation pairs fix the direction of the second photon once the first is detected---producing a coincidence geometric efficiency linear in detector solid angle ($\propto \Omega$)---the two cascade $\gamma$-rays in TOF-CGI are emitted with nearly independent directions, so dual-photon coincidence efficiency scales quadratically with solid-angle coverage ($\propto \Omega_1\Omega_2 \approx \Omega^2$). Long-axial-field-of-view (LAFOV) and total-body TOF-PET systems spanning $106\text{--}194\;\mathrm{cm}$~\cite{Cherry2018JNM,Badawi2019JNM,Spencer2021JNM,Prenosil2022JNM,Li2024JNM,Zhang2024JNM,Zhang2026EJNMMIPhys} therefore offer an order-of-magnitude sensitivity leap for cascade coincidence detection, while sub-$200\;\mathrm{ps}$ coincidence timing resolution (CTR) narrows the spatial thickness ($c\cdot\mathrm{CTR}/2$) of each hyperboloid shell across long oblique trajectories. Notably, Mercolli \textit{et al.}~\cite{Mercolli2026arXiv} recently showed on a $106\;\mathrm{cm}$ LAFOV PET/CT that standard clinical $511\;\mathrm{keV}$ acquisition and LOR reconstruction cannot localize $^{225}\mathrm{Ac}$ in phantoms because electron--positron pair production of the $1567\;\mathrm{keV}$ $\gamma$-ray occurs distributed throughout the surrounding medium along its exponential mean free path rather than at the $^{209}\mathrm{Tl}$ decay site. Realizing quantitative $^{225}\mathrm{Ac}$ imaging on LAFOV PET thus requires dedicated cascade gating paired with a 3D non-collinear hyperboloid reconstruction incorporating dual-energy attenuation, 3D spatially varying sensitivity, randoms, scatter, and depth-of-interaction (DOI) timing physics.

In this study, we establish an end-to-end Monte Carlo simulation and quantitative 3D rotational-hyperboloid list-mode ordered-subsets expectation-maximization (OSEM)~\cite{Hudson1994TMI,Parra1998TMI} reconstruction framework for $^{225}\mathrm{Ac}$/$^{209}\mathrm{Tl}$ TOF-CGI on a $148.2\;\mathrm{cm}$ LAFOV total-body PET research architecture modeled after the uMI Panorama GS system~\cite{Zhang2024JNM} using GATE~10 (OpenGATE~10.1.1)~\cite{Jan2004PMB,Salvadori2024PMB,Sarrut2026PMB,Krah2026PMB}. We formulate an activity-space list-mode OSEM algorithm on DOI-shifted crystal foci with an overflow-free exponentially modified Gaussian (EMG) timing kernel, exact dual-energy endpoint attenuation, 3D solid-angle sensitivity, six-class delayed randoms, model-based Klein--Nishina single scatter, and residual 3D point-spread function (PSF) modeling, executed on a high-throughput dual-GPU Triton and streaming ROOT engine capable of reconstructing $8.25\times 10^6$-voxel whole-body volumes. Using seven phantom studies---including uniform water-cylinder calibration, central point-source characterization, two-sphere resolvability, an eight-sphere dynamic-range series, a modified NEMA water torso, 18-position air/water count-transfer validation, and an anthropomorphic XCAT whole-body prostate-specific membrane antigen (PSMA) phantom~\cite{Segars2010MedPhys}---we demonstrate and validate the feasibility and quantitative performance of $^{225}\mathrm{Ac}$ TOF-CGI at the simulation level.

\section{Theory}
\label{sec:theory}

\begin{figure*}[!htbp]
\centering
\includegraphics[width=\textwidth]{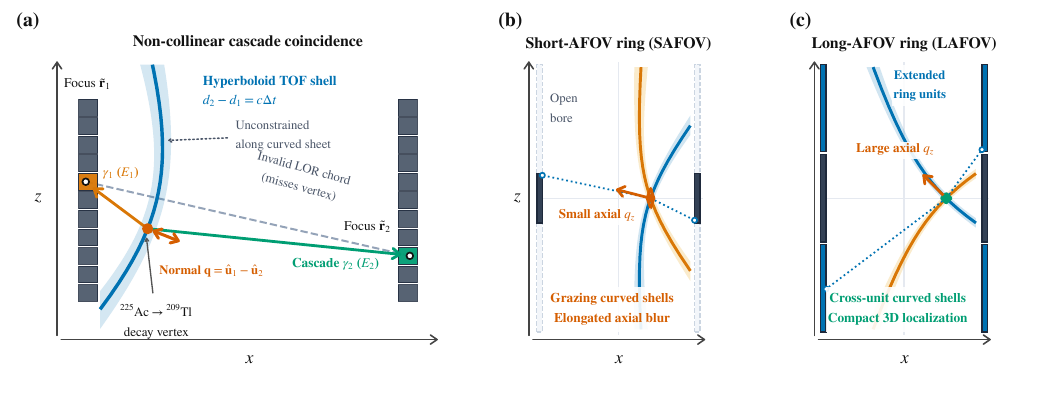}
\caption{Qualitative geometric principle of non-collinear $^{225}\mathrm{Ac}$/$^{209}\mathrm{Tl}$ time-of-flight cascade $\gamma$-ray imaging (TOF-CGI). (a) Single cascade coincidence: unlike collinear $511\;\mathrm{keV}$ annihilation pairs, the straight chord between DOI-shifted crystal foci $(\tilde{\mathbf{r}}_1,\tilde{\mathbf{r}}_2)$ misses the decay vertex, and the flight-path difference $d_2 - d_1 = c\Delta t$ constrains the emission site only along the local normal $\mathbf{q} = \hat{\mathbf{u}}_1 - \hat{\mathbf{u}}_2$ of a 3D rotational hyperboloid shell while leaving sheet-tangent directions unconstrained. (b) In a short-axial-field-of-view (SAFOV) ring, oblique photons escape the open bore and detected coincidences form nearly vertical hyperboloid shells with small axial normal components ($q_z$), crossing at shallow grazing angles with elongated axial blur. (c) In a long-axial-field-of-view (LAFOV) ring, extended multi-unit coverage captures cross-unit oblique coincidences that both increase dual-photon solid-angle acceptance and tilt the intersecting hyperboloid shells across the $z$-axis for compact 3D localization.}
\label{fig:concept}
\end{figure*}

\subsection{\texorpdfstring{$^{225}\mathrm{Ac}$}{225Ac} Decay Chain and the \texorpdfstring{$^{209}\mathrm{Tl}\to{}^{209}\mathrm{Pb}^*$}{209Tl->209Pb*} Cascade}
\label{subsec:decay}

The decay series of $^{225}\mathrm{Ac}$ proceeds through four $\alpha$ transitions and two $\beta^-$ decays to stable $^{209}\mathrm{Bi}$~\cite{Suliman2013ARI,Chen2015NDS}:
\begin{multline}
{}^{225}\mathrm{Ac} \xrightarrow[9.92\;\mathrm{d}]{\alpha}
{}^{221}\mathrm{Fr} \xrightarrow[4.80\;\mathrm{min}]{\alpha}
{}^{217}\mathrm{At} \xrightarrow[32.3\;\mathrm{ms}]{\alpha}
{}^{213}\mathrm{Bi} \\
\to
\left\{
\begin{aligned}
&\xrightarrow[\beta^-\;(97.91\%)]{} {}^{213}\mathrm{Po} \xrightarrow[3.72\;\mu\mathrm{s}]{\alpha} {}^{209}\mathrm{Pb} \\
&\xrightarrow[\alpha\;(2.09\%)]{} {}^{209}\mathrm{Tl} \xrightarrow[2.16\;\mathrm{min}]{\beta^-} {}^{209}\mathrm{Pb}^*
\end{aligned}
\right\}
\xrightarrow[3.25\;\mathrm{h}]{\beta^-} {}^{209}\mathrm{Bi}.
\label{eq:decay_chain}
\end{multline}
Under secular equilibrium, $B({}^{213}\mathrm{Bi}\to{}^{209}\mathrm{Tl})=0.0209$ of parent $^{225}\mathrm{Ac}$ decays feed $^{209}\mathrm{Tl}$. Over $99\%$ of $^{209}\mathrm{Tl}$ $\beta^-$ transitions populate the $1/2^-$ level of $^{209}\mathrm{Pb}$ at $2149.4\;\mathrm{keV}$, which de-excites via an $E1$ $117.2\;\mathrm{keV}$ transition ($I_{\gamma 0}=0.812$ per $^{209}\mathrm{Tl}$ decay) to the $1/2^+$ state at $2032.2\;\mathrm{keV}$ ($T_{1/2}=161\;\mathrm{ps}$), followed by the two-step $E2\text{--}E2$ cascade~\cite{Chen2015NDS}:
\begin{equation}
\begin{aligned}
1/2^+\;(2032.2\;\mathrm{keV})
&\xrightarrow{E2,\;465.14\;\mathrm{keV}} \\
5/2^+\;(1567.08\;\mathrm{keV},\;0.33\;\mathrm{ps})
&\xrightarrow{E2,\;1567.08\;\mathrm{keV}}
9/2^+\;(\text{g.s.}).
\end{aligned}
\label{eq:pb209_levels}
\end{equation}
Accounting for the intensity $I_{\gamma 1}=0.969$ of the $465.14\;\mathrm{keV}$ transition and the total internal conversion coefficient $\alpha_{\mathrm{tot}}=2.94\times 10^{-3}$ of the $1567.08\;\mathrm{keV}$ $E2$ transition ($P_{\gamma 2}=(1+\alpha_{\mathrm{tot}})^{-1}=0.99707$), the net correlated $(E_1,E_2)$ photon-pair yield per parent $^{225}\mathrm{Ac}$ disintegration is
\begin{equation}
\begin{aligned}
Y_{\mathrm{pair}} &= B({}^{213}\mathrm{Bi}\to{}^{209}\mathrm{Tl})\, I_{\gamma 1}\, P_{\gamma 2} \\
&= 2.0193\times 10^{-2}\;\text{pairs}\,\mathrm{Bq}^{-1}\,\mathrm{s}^{-1}.
\end{aligned}
\label{eq:pair_yield}
\end{equation}
For an unpolarized $1/2^+\xrightarrow{E2}5/2^+\xrightarrow{E2}9/2^+$ sequence, the inter-photon opening angle $\theta_{12}$ follows the theoretical directional correlation
\begin{equation}
W(\theta_{12}) = 1 + A_2 P_2(\cos\theta_{12}) + A_4 P_4(\cos\theta_{12}),
\label{eq:ang_corr}
\end{equation}
where $P_\ell$ denotes the Legendre polynomial of degree $\ell$, $A_2 = 5/49 \approx +0.1020$, and $A_4 = 4/441 \approx +0.0091$~\cite{Chen2015NDS}. Alongside the $^{209}\mathrm{Tl}$ cascade, secular-equilibrium $^{225}\mathrm{Ac}$ emits unpaired daughter $\gamma$-rays at $218.0\;\mathrm{keV}$ from $^{221}\mathrm{Fr}$ ($0.1144\;\gamma\,\mathrm{Bq}^{-1}\,\mathrm{s}^{-1}$) and $440.45\;\mathrm{keV}$ from $^{213}\mathrm{Bi}$ ($0.2594\;\gamma\,\mathrm{Bq}^{-1}\,\mathrm{s}^{-1}$); the latter sits directly at the lower edge of the low-energy photopeak gate and dominates the single-channel count rate in volumetric sources.

\subsection{Non-Collinear Coincidence Geometry and 3D Rotational Hyperboloid}
\label{subsec:hyperboloid}

Consider coincidence event $i$ consisting of an energy-ordered photon pair with measured energies $E_{i1}\in\mathcal{W}_1$ (low-energy gate around $465.14\;\mathrm{keV}$) and $E_{i2}\in\mathcal{W}_2$ (high-energy gate around $1567.08\;\mathrm{keV}$), timestamps $(t_{i1},t_{i2})$, and arrival-time difference $\Delta t_i = t_{i2}-t_{i1}$. Because $\theta_{12}$ spans $(0,\pi)$ continuously according to Eq.~\eqref{eq:ang_corr}, the emission vertex $\mathbf{x}_j\in\mathbb{R}^3$ does not lie on the chord connecting the two crystals. Instead, denoting the effective 3D interaction endpoints in the two detectors by $\tilde{\mathbf{r}}_{i1}$ and $\tilde{\mathbf{r}}_{i2}$, the photon path lengths from voxel center $\mathbf{x}_j$ are
\begin{equation}
d_{ij,1} = \lVert \mathbf{x}_j - \tilde{\mathbf{r}}_{i1} \rVert_2, \qquad
d_{ij,2} = \lVert \mathbf{x}_j - \tilde{\mathbf{r}}_{i2} \rVert_2,
\label{eq:distances}
\end{equation}
yielding the geometric time-of-flight difference
\begin{equation}
\Delta t_{ij}^{\mathrm{geom}} = \frac{d_{ij,2} - d_{ij,1}}{c},
\label{eq:dt_geom}
\end{equation}
where $c = 0.299792458\;\mathrm{mm/ps}$ is the speed of light in vacuum. In the absence of timing uncertainty, the locus of points satisfying $d_{ij,2}-d_{ij,1}=\Delta d_i = c\Delta t_i$ (for $\lvert c\Delta t_i\rvert < \lVert\tilde{\mathbf{r}}_{i2}-\tilde{\mathbf{r}}_{i1}\rVert_2$) forms one sheet of a two-sheeted 3D rotational hyperboloid with foci $(\tilde{\mathbf{r}}_{i1},\tilde{\mathbf{r}}_{i2})$ and symmetry axis along $\tilde{\mathbf{r}}_{i2}-\tilde{\mathbf{r}}_{i1}$. Finite timing resolution thickens this surface into a 3D hyperbolic shell of full width at half maximum (FWHM) $\approx c\cdot\mathrm{CTR}_{\mathrm{FWHM}}/2$ along the inter-focal axis. Because a single coincidence constrains the vertex only along the local shell normal $\mathbf{q}_i = \hat{\mathbf{u}}_{i1} - \hat{\mathbf{u}}_{i2}$ (with $\hat{\mathbf{u}}_{ik}$ denoting the unit vector from the vertex to $\tilde{\mathbf{r}}_{ik}$) while leaving sheet-tangent directions unconstrained [Fig.~\ref{fig:concept}(a)], three-dimensional localization relies on intersecting hyperboloids across diverse orientations; extending the detector ring from a short bore [Fig.~\ref{fig:concept}(b)] to a multi-unit LAFOV geometry [Fig.~\ref{fig:concept}(c)] captures oblique cross-unit coincidences that tilt the intersecting shells across the axial direction for compact 3D localization alongside higher solid-angle sensitivity.

\subsection{Conditional Mean DOI Endpoints and Oblique Crystal Stopping}
\label{subsec:doi_stopping}

At $465.14$ and $1567.08\;\mathrm{keV}$, photons penetrate deeply into lutetium-yttrium oxyorthosilicate (LYSO) crystals of radial thickness $L=18.10\;\mathrm{mm}$, and oblique cross-unit rays in a $148.2\;\mathrm{cm}$ bore traverse variable crystal chord lengths. Assigning interactions to the crystal entrance face or geometric center would introduce systematic radial parallax and timing bias. For a photon of energy $E_k$ ($k\in\{1,2\}$) entering a crystal at incidence cosine $\cos\vartheta_{jk} = \max(\hat{\mathbf{u}}_{jk}\cdot\hat{\mathbf{n}}_k,\cos\vartheta_{\min})$ relative to the outward radial crystal normal $\hat{\mathbf{n}}_k$ (with $\hat{\mathbf{u}}_{jk}=(\tilde{\mathbf{r}}_{ik}-\mathbf{x}_j)/\lVert\tilde{\mathbf{r}}_{ik}-\mathbf{x}_j\rVert_2$ and $\cos\vartheta_{\min}=0.25$), the analytical truncated-exponential conditional mean interaction depth measured from the inner crystal face is
\begin{multline}
\bar{d}(E_k,\cos\vartheta_{jk}) = \frac{\cos\vartheta_{jk}}{\mu_{\mathrm{LYSO}}(E_k)} \\
- \frac{L}{\exp\!\bigl[\mu_{\mathrm{LYSO}}(E_k)L/\cos\vartheta_{jk}\bigr]-1}.
\label{eq:mean_doi}
\end{multline}
At normal incidence ($\cos\vartheta_{jk}=1$) in $\rho=7.100\;\mathrm{g/cm^3}$ $\mathrm{Lu}_{1.8}\mathrm{Y}_{0.2}\mathrm{SiO}_5$ ($\mu_{465.1}=0.09121\;\mathrm{mm}^{-1}$, $\mu_{1567.1}=0.03467\;\mathrm{mm}^{-1}$), Eq.~\eqref{eq:mean_doi} gives $\bar{d}_{465}=6.67\;\mathrm{mm}$ and $\bar{d}_{1567}=8.11\;\mathrm{mm}$. Shifting each quantized crystal coordinate radially to its energy-specific conditional mean depth yields the effective focal endpoints $\tilde{\mathbf{r}}_{ik}$ and a synthesized DOI-compensated pair timing resolution of $\mathrm{CTR}_{\mathrm{FWHM}}=189.0\;\mathrm{ps}$ ($\sigma_t = \mathrm{CTR}_{\mathrm{FWHM}}/[2\sqrt{2\ln 2}] = 80.26\;\mathrm{ps}$). Simultaneously, the angle-dependent LYSO interaction probability along effective crystal chord $L_{\mathrm{eff}}(\hat{\mathbf{u}}_{jk},\hat{\mathbf{n}}_k)$,
\begin{multline}
\varepsilon_{\mathrm{stop}}(\hat{\mathbf{u}}_{jk},\hat{\mathbf{n}}_k;E_k) \\
= 1 - \exp\!\bigl[-\mu_{\mathrm{LYSO}}(E_k)L_{\mathrm{eff}}(\hat{\mathbf{u}}_{jk},\hat{\mathbf{n}}_k)\bigr],
\label{eq:stopping}
\end{multline}
is incorporated into both per-event hyperboloid weights and voxelwise 3D sensitivity integration.

\subsection{Overflow-Free Exponentially Modified Gaussian Timing Kernel}
\label{subsec:emg}

Because the $E_2=1567.08\;\mathrm{keV}$ transition is delayed relative to $E_1=465.14\;\mathrm{keV}$ by the nuclear decay time $\delta t_{\mathrm{nuc}}\sim\mathrm{Exp}(\lambda)$ of the $1567.08\;\mathrm{keV}$ intermediate state ($\lambda = \ln 2/T_{1/2,\mathrm{int}} = 2.1004\;\mathrm{ps}^{-1}$, mean lifetime $\tau = \lambda^{-1} = 0.4761\;\mathrm{ps}$), the timing residual $u_{ij} = \Delta t_i - \Delta t_{ij}^{\mathrm{geom}}$ is governed by the convolution of an exponential distribution with a zero-mean Gaussian timing response $\mathcal{N}(0,\sigma_t^2)$. Evaluating the naive closed-form EMG density overflows IEEE-754 double precision because $\frac{1}{2}(\lambda\sigma_t)^2 \approx 1.42\times 10^4 \gg 709.78$. Expressing the density via the scaled complementary error function $\erfcx(z)=e^{z^2}\erfc(z)$ eliminates catastrophic exponentiation across all $u_{ij}\in\mathbb{R}$:
\begin{multline}
p_{\mathrm{EMG}}(u_{ij};\tau,\sigma_t) = \frac{1}{2\tau}\exp\!\left(-\frac{u_{ij}^2}{2\sigma_t^2}\right) \\
\times \erfcx\!\left(\frac{\sigma_t}{\sqrt{2}\,\tau} - \frac{u_{ij}}{\sqrt{2}\,\sigma_t}\right),
\label{eq:emg}
\end{multline}
evaluated via its exact non-negative branch split for $z<0$. Inverting the cumulative distribution $F_{\mathrm{EMG}}$ at a two-sided tail probability $\alpha_{\mathrm{tail}}=10^{-4}$ defines a state-independent residual support window $[u_{\min},u_{\max}]=[-311.79,+312.74]\;\mathrm{ps}$ (corresponding to a spatial shell half-thickness of $46.8\;\mathrm{mm}$). Both prompt and delayed coincidences are retained if and only if their equal-tail hyperboloid shell $[u_{\min},u_{\max}]$ intersects the active reconstruction domain $\Omega_{\mathrm{active}}$, ensuring matched measurement support between prompt events, delayed randoms, and forward sensitivity.

\subsection{Dual-Energy Attenuation, 3D Sensitivity, Randoms, Single Scatter, and Residual PSF}
\label{subsec:system_response}

Along the two non-collinear segments connecting voxel $\mathbf{x}_j$ to focal endpoints $\tilde{\mathbf{r}}_{i1}$ and $\tilde{\mathbf{r}}_{i2}$, dual-energy Beer--Lambert survival through the heterogeneous linear attenuation fields $\mu(\mathbf{s},E_1)$ and $\mu(\mathbf{s},E_2)$ is
\begin{equation}
a_{ij} = \exp\!\left(
  -\int_{\mathbf{x}_j}^{\tilde{\mathbf{r}}_{i1}} \mu(\mathbf{s},E_1)\,\mathrm{d}\ell
  -\int_{\mathbf{x}_j}^{\tilde{\mathbf{r}}_{i2}} \mu(\mathbf{s},E_2)\,\mathrm{d}\ell
\right).
\label{eq:attenuation}
\end{equation}
Combining solid-angle propagation, angular correlation $W(\theta_{ij,12})$, oblique crystal stopping, dual-energy survival $a_{ij}$, and the EMG timing density yields the unscaled primary system matrix element for coincidence $i$ and voxel $j$:
\begin{multline}
H_{ij} = Y_{\mathrm{pair}}\, a_{ij}\, W(\theta_{ij,12})
\prod_{k=1}^{2} \frac{\varepsilon_{\mathrm{stop}}(\hat{\mathbf{u}}_{jk},\hat{\mathbf{n}}_k;E_k)\,\Delta A_{\perp,ik}}{4\pi d_{ij,k}^2} \\
\times p_{\mathrm{EMG}}\!\bigl(\Delta t_i - \Delta t_{ij}^{\mathrm{geom}};\tau,\sigma_t\bigr)\,\mathbb{I}\!\bigl(u_{ij}\in[u_{\min},u_{\max}]\bigr),
\label{eq:hij}
\end{multline}
where $\Delta A_{\perp,ik}$ is the projected detector element area. Summing over all accepted detector pairs and integrating over the active TOF support gives the unscaled voxel sensitivity $s_j$ ($\mathrm{cps/MBq}$). Because multi-crystal block summation, photopeak energy-window truncation, and surface quadrature introduce a geometry-independent efficiency factor, $s_j$ (and $H_{ij}$) is scaled by a single scalar count-response calibration factor $\hat{\kappa}$ fitted once on an independent uniform water cylinder without ground-truth image tuning.

To preserve Poisson statistics in low-count regimes without noise-amplifying pre-subtraction~\cite{Liubchenko2025EJNMMIPhys}, randoms and scatter enter additively in the forward denominator:
\begin{enumerate}
\item \textit{Six-class delayed randoms ($r_i$):} Delayed coincidences collected in an off-peak window $[t_{\mathrm{del}}, t_{\mathrm{del}} + m W_c]$ ($m=25$) and filtered through identical energy, chord, and active-domain hyperboloid support gates are partitioned into the six symmetric axial unit-pair classes $c(i)=(u_{\min},u_{\max})\in\{(0,0),(1,1),(2,2),(0,1),(1,2),(0,2)\}$, yielding per-event randoms rate density $r_i$ that tracks axial variations in single-photon count rates across whole-body tracer distributions.
\item \textit{Model-based single-scatter simulation ($s_{\mathrm{sc},i}$):} Extending 3D single-scatter simulation~\cite{Watson2000TNS} to non-collinear dual-energy cascades, one photon is assumed unscattered while its partner undergoes a single Compton interaction at coarse scatter vertices $\mathbf{x}_s$ inside the attenuating medium. Integrating pre- and post-scatter attenuation, the differential Klein--Nishina cross section $\mathrm{d}\sigma_{\mathrm{KN}}/\mathrm{d}\Omega$, Gaussian energy-blurred gate acceptance $\mathcal{A}_k(E'_k;\mathcal{W}_k)$ for scattered energy $E'_k$, and EMG TOF weighting over $\mathbf{x}_s$ supplies both per-event scatter density $s_{\mathrm{sc},i}$ during OSEM updates and the integrated forward scatter count rate $R_{\mathrm{sc}}$ during count-response calibration.
\item \textit{Residual 3D PSF ($\mathbf{P}$):} A column-stochastic 3D separable Gaussian operator $\mathbf{P}$ ($\mathbf{1}^\top\mathbf{P}=\mathbf{1}^\top$)~\cite{Panin2006TMI} models residual block-centroid positioning and finite-voxel discretization blur, giving the calibrated effective voxel sensitivity $\mathbf{S}_{\mathrm{eff}} = \mathbf{P}^\top(\hat{\kappa}\mathbf{s})$.
\end{enumerate}

\subsection{Activity-Space List-Mode OSEM Update}
\label{subsec:osem}

Because each event's measurement coordinate $(\tilde{\mathbf{r}}_{i1},\tilde{\mathbf{r}}_{i2},\Delta t_i)$ resides in a high-dimensional continuous-discrete space ($>1.6\times 10^{11}$ crystal pairs $\times$ TOF bins), reconstruction is formulated directly in list mode~\cite{Hudson1994TMI,Parra1998TMI}. Partitioning the $N$ support-selected prompt coincidences acquired over scan duration $T$ into $M=20$ ordered subsets $\{\mathcal{S}_m\}_{m=1}^{M}$ with subset fractions $\omega_m = \lvert\mathcal{S}_m\rvert/N$, the activity vector $\mathbf{a}\in\mathbb{R}_{\ge 0}^{J}$ (in physical $\mathrm{MBq/voxel}$) is updated over $K=5$ full iterations ($100$ subset updates) via
\begin{multline}
\mathbf{a}^{(k,m)} = \frac{\mathbf{a}^{(k,m-1)}}{\omega_m T \mathbf{S}_{\mathrm{eff}}} \\
\odot \mathbf{P}^\top \!\left(
  \sum_{i\in\mathcal{S}_m}
  \frac{T\hat{\kappa}\mathbf{H}_{i,:}^\top}{\max\!\bigl(T\hat{\kappa}\mathbf{H}_{i,:}\mathbf{P}\mathbf{a}^{(k,m-1)} + r_i + s_{\mathrm{sc},i},\;\epsilon\bigr)}
\right),
\label{eq:osem}
\end{multline}
where $\odot$ and division act elementwise and $\epsilon=10^{-30}$ guards zero-denominator divisions. Equation~\eqref{eq:osem} converges directly in absolute activity per voxel, yielding activity concentration $\mathbf{c} = 10^3\mathbf{a}/V_{\mathrm{voxel}}$ in $\mathrm{kBq/mL}$ (for voxel volume $V_{\mathrm{voxel}}$ in $\mathrm{mL}$) without post-hoc ROI renormalization.

\section{Methods}
\label{sec:methods}

\subsection{Research Scanner Geometry and Scintillator Specification}
\label{subsec:scanner}

All Monte Carlo particle transport simulations were performed in OpenGATE~10.1.1 (built on Geant4~11.4)~\cite{Agostinelli2003NIMA,Allison2016NIMA,Jan2004PMB,Sarrut2026PMB,Krah2026PMB}. We modeled a $148.2\;\mathrm{cm}$ nominal AFOV total-body PET research scanner inspired by the published geometric summary of the three-unit uMI Panorama GS architecture~\cite{Zhang2024JNM} (explicitly constructed as an academic research model rather than a proprietary vendor CAD specification). The detector cylinder has a crystal-center ring radius $R_{\mathrm{ring}}=425.0\;\mathrm{mm}$ (inner bore diameter $\sim 832\;\mathrm{mm}$, nominal ring diameter $850.0\;\mathrm{mm}$) organized hierarchically into $34$ azimuthal sectors $\times$ $3$ axial units ($494.0\;\mathrm{mm}$ axial unit pitch) $\times$ $7$ axial detector cells per unit ($70.57\;\mathrm{mm}$ cell pitch; $714$ cells in total). Each detector cell comprises a $24\times 24$ array of individual crystals measuring $2.76\times 2.76\times 18.10\;\mathrm{mm}^3$ on a $2.85\;\mathrm{mm}$ transverse and axial pitch, totaling $411{,}264$ individual crystals ($816$ crystals per ring across $504$ axial rings).

The scintillator material was specified as stoichiometric $\mathrm{Lu}_{1.8}\mathrm{Y}_{0.2}\mathrm{SiO}_5$ (LYSO) with mass density $\rho=7.100\;\mathrm{g/cm^3}$ (elemental mass fractions: Lu $71.45\%$, O $18.15\%$, Si $6.37\%$, Y $4.03\%$). Its photon interaction cross sections in Geant4 were cross-checked against NIST XCOM reference tables~\cite{Berger2010XCOM}, giving linear attenuation coefficients of $\mu_{465.1}=0.09121\;\mathrm{mm}^{-1}$ at $465.14\;\mathrm{keV}$ and $\mu_{1567.1}=0.03467\;\mathrm{mm}^{-1}$ at $1567.08\;\mathrm{keV}$ (Table~\ref{tab:system}).

\begin{table}[!htbp]
\caption{System specifications and central $^{225}\mathrm{Ac}$/$^{209}\mathrm{Tl}$ point-source performance on the $148.2\;\mathrm{cm}$ LAFOV PET research model.}
\label{tab:system}
\begin{ruledtabular}
\begin{tabular}{ll}
Parameter / Metric & Value \\
\hline
Nominal axial FOV & $1482.0\;\mathrm{mm}$ ($3$ units) \\
Ring radius $R_{\mathrm{ring}}$ & $425.0\;\mathrm{mm}$ ($\varnothing 850\;\mathrm{mm}$) \\
Detector hierarchy & $34\times 3\times 7\times 24^2$ \\
Total LYSO crystals & $411{,}264$ ($504$ rings) \\
Crystal size / pitch & $2.76^2\times 18.10$ / $2.85\;\mathrm{mm}$ \\
$\mathrm{Lu}_{1.8}\mathrm{Y}_{0.2}\mathrm{SiO}_5$ density & $7.100\;\mathrm{g/cm^3}$ \\
LYSO $\mu_{465.1}$, $\mu_{1567.1}$ & $0.09121$, $0.03467\;\mathrm{mm}^{-1}$ \\
Trigger / block sum & $50.0\;\mathrm{keV}$ / $576$ crystals \\
Energy res.\ ($511\;\mathrm{keV}$) & $9.7\%$ FWHM \\
Gates $\mathcal{W}_1$, $\mathcal{W}_2$ & $[440,554]$, $[1467,2000]\;\mathrm{keV}$ \\
Unit windows $W_c$ & $4.7$, $6.2$, $8.3\;\mathrm{ns}$ \\
DOI-compensated CTR & $190.17\;\mathrm{ps}$ FWHM \\
Central sensitivity & $862.60\;\mathrm{cps/MBq}$ \\
Efficiency / $^{209}\mathrm{Tl}$ decay & $4.127\%$ \\
Efficiency / $(E_1,E_2)$ pair & $4.272\%$ \\
Gain vs.\ $28\;\mathrm{cm}$ sub-bore & $9.14\times$ (vs.\ $94.38\;\mathrm{cps/MBq}$) \\
Analytical $\Omega^2$ vs.\ $30\;\mathrm{cm}$ & $6.79\times$ \\
FWHM ($x,y,z$) & $13.09, 13.01, 16.00\;\mathrm{mm}$ \\
\end{tabular}
\end{ruledtabular}
\end{table}

\subsection{Digitizer Readout, Coincidence Gating, and Randoms Estimation}
\label{subsec:readout}

High-energy $1567.08\;\mathrm{keV}$ photons interact in LYSO predominantly via Compton scattering followed by secondary photoelectric absorption across neighboring crystals within the same detector block. Modeling the digitization chain~\cite{Salvadori2024PMB}, individual crystal hits were subjected to a $50.0\;\mathrm{keV}$ pre-summation trigger threshold and summed within each $24\times 24$ ($576$-crystal) detector cell using energy-weighted centroid positioning, followed by Gaussian energy blurring of $9.7\%$ FWHM at $511\;\mathrm{keV}$ (scaling inversely with $\sqrt{E}$), timing Gaussian blurring yielding a DOI-compensated pair CTR of $189.0\;\mathrm{ps}$ FWHM, $6.1\;\mathrm{ps}$ TOF bin quantization, and wide-window single-photon recording across $[320.0,2000.0]\;\mathrm{keV}$. Intra-block summation recovers multi-crystal Compton-to-photoelectric showers and increases cascade coincidence sensitivity by $2.65\times$ compared with isolated single-crystal readout.

Cascade coincidences were selected using asymmetric dual photopeak energy windows $\mathcal{W}_1 = [440.0,554.0]\;\mathrm{keV}$ and $\mathcal{W}_2 = [1467.0,2000.0]\;\mathrm{keV}$~\cite{Caravaca2026JNM}. Setting the lower bound of $\mathcal{W}_2$ at $1467.0\;\mathrm{keV}$---well above the $1347.4\;\mathrm{keV}$ Compton edge of $1567.08\;\mathrm{keV}$---prevents single $1567.08\;\mathrm{keV}$ photons that scatter between two blocks from mimicking a true $(E_1,E_2)$ pair. A minimum transaxial detector chord cut $\sqrt{\Delta x^2 + \Delta y^2}\ge 400.0\;\mathrm{mm}$ rejected short-range inter-block scatter, and axial unit-difference coincidence timing windows were set to $W_c \in \{4.7, 6.2, 8.3\}\;\mathrm{ns}$ for axial unit separations $\lvert\Delta u\rvert \in \{0, 1, 2\}$, respectively. Delayed coincidences were simultaneously sampled across $[50.0, 50.0 + 25 W_c]\;\mathrm{ns}$ ($25$-fold variance reduction) and grouped into the six symmetric unit-pair classes to estimate $r_i$.

\subsection{Secular-Equilibrium \texorpdfstring{$^{225}\mathrm{Ac}$}{225Ac} Source Model}
\label{subsec:source}

To capture both the correlated signal cascade and the dominant single-channel background of the decay chain without tracking short-range $\alpha$/$\beta^-$ charged particles, the $^{225}\mathrm{Ac}$ source generator emitted all image-relevant discrete secular-equilibrium $\gamma$-lines per Becquerel of $^{225}\mathrm{Ac}$: (i) unpaired $^{221}\mathrm{Fr}$ $218.0\;\mathrm{keV}$ photons ($0.1144\;\gamma\,\mathrm{Bq}^{-1}\,\mathrm{s}^{-1}$), which contribute to pre-summation block pileup above $50\;\mathrm{keV}$; (ii) unpaired $^{213}\mathrm{Bi}$ $440.45\;\mathrm{keV}$ photons ($0.2594\;\gamma\,\mathrm{Bq}^{-1}\,\mathrm{s}^{-1}$), approximately $50.9\%$ of whose energy-blurred full-energy depositions fall inside $\mathcal{W}_1=[440.0,554.0]\;\mathrm{keV}$ and generate realistic random coincidences when paired with unrelated high-energy photons; and (iii) correlated $^{209}\mathrm{Tl}\to{}^{209}\mathrm{Pb}^*$ cascade photons at $117.2\;\mathrm{keV}$ ($I_{\gamma 0}=0.812$), $465.14\;\mathrm{keV}$ ($I_{\gamma 1}=0.969$), and $1567.08\;\mathrm{keV}$ ($P_{\gamma 2}=0.99707$), sampled per decay with an exponentially distributed $0.33\;\mathrm{ps}$ half-life delay on the $1567.08\;\mathrm{keV}$ photon and the $E2\text{--}E2$ angular distribution of Eq.~\eqref{eq:ang_corr}.

\subsection{Phantom Experimental Protocols}
\label{subsec:phantoms}

Seven phantom experiments sharing an identical detector, digitization, gating, and $5\text{-iteration}\times 20\text{-subset}$ ($100$-update) reconstruction configuration were conducted:
\begin{enumerate}
\item \textit{Uniform water cylinder (calibration and held-out validation):} A centered water cylinder ($R=50.0\;\mathrm{mm}$, $H=100.0\;\mathrm{mm}$, volume $785.4\;\mathrm{mL}$) filled with $4.0\;\mathrm{kBq/mL}$ $^{225}\mathrm{Ac}$ (total activity $\pi = 3.1416\;\mathrm{MBq}$) was scanned for $T=600\;\mathrm{s}$ and reconstructed on a $40\times 40\times 36$ grid ($4.0\;\mathrm{mm}$ isotropic voxels) using a voxelized NIST XCOM water attenuation map ($\mu_{465.1}=0.009984\;\mathrm{mm}^{-1}$, $\mu_{1567.1}=0.005625\;\mathrm{mm}^{-1}$). One realization fitted $\hat{\kappa}$, and two statistically independent Monte Carlo realizations evaluated held-out whole-image activity closure and interior uniformity.
\item \textit{Central point-like source:} A $5.80\;\mathrm{MBq}$ spherical $^{225}\mathrm{Ac}$ source ($R_{\mathrm{active}}=2.0\;\mathrm{mm}$ enclosed in a $R=5.0\;\mathrm{mm}$ water vial) at scanner isocenter $(0,0,0)$ was acquired for $T=15\;\mathrm{s}$ and reconstructed on a $40\times 40\times 32$ grid ($4.0\;\mathrm{mm}$ voxels) to characterize the post-summation singles spectrum, $(E_1,E_2)$ coincidence locus, DOI-compensated CTR, central coincidence sensitivity, axial-acceptance sensitivity scaling, and 3-axis spatial resolution.
\item \textit{Two-sphere statistical resolvability:} Two spherical sources ($R_{\mathrm{active}}=2.0\;\mathrm{mm}$ in $R=4.0\;\mathrm{mm}$ water vials) placed at $(\pm 24,0,0)\;\mathrm{mm}$ ($48.0\;\mathrm{mm}$ center-to-center separation) with a $4:1$ activity ratio ($8.8\;\mathrm{kBq}$ versus $2.2\;\mathrm{kBq}$; $11.0\;\mathrm{kBq}$ total) were simulated across $n=5$ independent $1800\;\mathrm{s}$ realizations on a $40\times 40\times 32$ ($4.0\;\mathrm{mm}$) grid to test statistical peak-and-valley resolvability at low focal activity.
\item \textit{Eight-sphere concentration series:} Eight active spheres ($R_{\mathrm{active}}=2.0\;\mathrm{mm}$ in $R=4.0\;\mathrm{mm}$ water vials) arranged in a $4\times 2$ transaxial-plane array ($70.0\;\mathrm{mm}$ pitch at $z=0\;\mathrm{mm}$) spanning $0.34$, $0.69$, $1.38$, $2.75$, $5.50$, $11.00$, $22.00$, and $44.00\;\mathrm{kBq}$ ($87.66\;\mathrm{kBq}$ total) were scanned for $600\;\mathrm{s}$ and reconstructed on a $72\times 44\times 24$ ($4.0\;\mathrm{mm}$) grid to evaluate dynamic-range linearity across two orders of magnitude.
\item \textit{Modified NEMA water torso phantom:} A D-shaped NEMA IEC water torso ($214\;\mathrm{mm}$ axial length, warm water background at $4.0\;\mathrm{kBq/mL}$, without a central lung insert) containing three hot spheres of inner diameter $28$, $37$, and $60\;\mathrm{mm}$ filled at $40.0\;\mathrm{kBq/mL}$ ($10:1$ sphere-to-background ratio; $51.70\;\mathrm{MBq}$ total activity) was scanned for $600\;\mathrm{s}$ and reconstructed on a $70\times 54\times 50$ grid ($4.5\;\mathrm{mm}$ isotropic voxels) with a $+6.0\;\mathrm{mm}$ dilated body-contour support mask.
\item \textit{Anthropomorphic XCAT whole-body PSMA phantom:} A head-first-supine 3D XCAT adult male anatomy~\cite{Segars2010MedPhys} discretized onto $223\times 90\times 411$ isotropic $3.0\;\mathrm{mm}$ voxels ($8{,}248{,}770$ total voxels; $1233\;\mathrm{mm}$ axial extent positioned with $250\;\mathrm{mm}$ cranial clearance inside the $+741\;\mathrm{mm}$ bore rim; $2{,}785{,}198$ active $+6.0\;\mathrm{mm}$ body-contour voxels) mapped $17$ Geant4 tissue compositions (verified within $0.33\%$ of NIST XCOM, e.g., cortical/spine bone $\mu_{465.1}=0.01379\;\mathrm{mm}^{-1}$, $\mu_{1567.1}=0.00780\;\mathrm{mm}^{-1}$). Modeling a $24\;\mathrm{h}$ post-injection $[^{225}\mathrm{Ac}]\mathrm{Ac\text{-}PSMA}$ distribution ($11.2548\;\mathrm{MBq}$ total activity, $T=600\;\mathrm{s}$), activity populated six organ compartments---prostate target ($24.0\;\mathrm{kBq/mL}$, $19.04\;\mathrm{mL}$), kidneys ($12.0\;\mathrm{kBq/mL}$, $352.03\;\mathrm{mL}$), salivary glands ($9.0\;\mathrm{kBq/mL}$, $110.11\;\mathrm{mL}$), urinary bladder ($6.0\;\mathrm{kBq/mL}$, $189.57\;\mathrm{mL}$), spleen ($3.0\;\mathrm{kBq/mL}$, $180.04\;\mathrm{mL}$), and liver ($2.0\;\mathrm{kBq/mL}$, $1773.85\;\mathrm{mL}$)---plus three parenchymal lung metastases at $40.0\;\mathrm{kBq/mL}$ in the right upper lobe (Lesion~4~R, $5.48\;\mathrm{mL}$), right lower juxta-hepatic lung (Lesion~1~R, $2.46\;\mathrm{mL}$), and left upper lobe (Lesion~3~L, $1.00\;\mathrm{mL}$), alongside an unmasked zero-activity lung control VOI ($3.97\;\mathrm{mL}$, $0.0\;\mathrm{kBq/mL}$).
\item \textit{18-position point-source count-transfer validation:} To test forward detector-response, attenuation, and single-scatter accuracy independently of image-space regularization, a $5.80\;\mathrm{MBq}$ point source ($R_{\mathrm{active}}=0.5\;\mathrm{mm}$) was simulated across the $3\times 3$ spatial grid $x\in\{0,100,200\}\;\mathrm{mm}\times z\in\{0,300,600\}\;\mathrm{mm}$ ($1200\;\mathrm{mm}$ axial span) both in air ($T=130\text{--}240\;\mathrm{s}$) and inside a centered $20\;\mathrm{cm}$-diameter, $20\;\mathrm{cm}$-long water cylinder ($T=745\text{--}1330\;\mathrm{s}$, $\sim 6.8\times 10^5\text{--}8.6\times 10^5$ measured prompts per position).
\end{enumerate}

\subsection{Dual-GPU Reconstruction Engine and Streaming Data Pipeline}
\label{subsec:gpu_engine}

Evaluating exact dual-energy ray integrals and 3D hyperbolic shells across $8.25\times 10^6$ whole-body voxels and $\sim 10^6\text{--}10^7$ list-mode coincidences is computationally prohibitive on conventional CPU projectors. We implemented a dual-GPU reconstruction engine in PyTorch and OpenAI Triton~\cite{Tillet2019MAPL} combining three algorithmic accelerations:
\begin{enumerate}
\item \textit{Exact 3D DDA ray traversal and conservative tile pruning:} Optical depths in Eq.~\eqref{eq:attenuation} are integrated via 3D Amanatides--Woo digital differential analyzer (DDA) voxel traversal~\cite{Amanatides1987Eurographics}. Prior to fine voxel evaluation, the active volume is partitioned into $4\times 4\times 4$ voxel tiles, and tiles whose bounding spheres lie outside $[u_{\min},u_{\max}]$ are conservatively pruned.
\item \textit{VRAM sparse caching and fused $4\times 4\times 4$ L2-resident Triton kernels:} For moderate grids ($<2\times 10^6$ voxels), pruned sparse hyperboloid weights are cached across iterations in GPU memory, completing each OSEM iteration in $<0.5\;\mathrm{s}$. For whole-body XCAT grids ($8.25\times 10^6$ voxels), on-the-fly fused $4\times 4\times 4$ Triton forward/backprojection and sensitivity kernels keep attenuation tiles resident in GPU L2 cache while accumulating inner reductions in IEEE-754 double precision via inline PTX instructions. On dual data-center GPUs ($97.5\%$ active dual-GPU utilization), the fused kernel achieves a $120\times$ ($119.99\times$) operator speedup over an unpruned single-GPU baseline while maintaining a relative $L_1$ difference of $3.8\times 10^{-8}$ (sensitivity relative $L_1$ difference $1.95\times 10^{-7}$) against pure double-precision reference traversal.
\item \textit{Pre-calibrated residual PSF and bounded streaming ROOT ingestion:} The separable 3D Gaussian residual PSF ($\mathrm{FWHM}=[4.08,4.08,1.01]\;\mathrm{mm}$ along $x,y,z$) was calibrated once from high-count point-source residuals and held fixed across all phantoms. Multi-gigabyte OpenGATE ROOT hit streams (up to $2.9\times 10^9$ singles, $\sim 70\;\mathrm{GiB}$) are ingested in bounded $20\times 10^6$-row chunks for block summation, prompt/delayed coincidence pairing, and hyperboloid support filtering, bounding host memory consumption below $15\;\mathrm{GiB}$.
\end{enumerate}

\subsection{Quantitative Evaluation Metrics}
\label{subsec:metrics}

All region-of-interest (ROI) analyses were performed strictly in physical coordinates ($\mathrm{mm}$). On the calibration water cylinder, the scalar count-response factor was determined from support-selected prompts $N$, six-class delayed randoms $B$, scan time $T$, and unscaled unit-activity primary-plus-scatter rate $R_{\mathrm{unit}}$ as
\begin{equation}
\hat{\kappa} = \frac{N - B}{T\, R_{\mathrm{unit}}}.
\label{eq:kappa}
\end{equation}
Whole-image activity bias was computed as $(\sum_j a_j - A_{\mathrm{true}})/A_{\mathrm{true}}$, and background variability in eroded uniform regions ($10\;\mathrm{mm}$ inward boundary guard) was quantified by the voxelwise coefficient of variation ($\mathrm{CoV}=\mathrm{SD}/\mathrm{mean}$). Point-source spatial resolution along $x$, $y$, and $z$ was measured by linear half-maximum interpolation on 1D orthogonal profiles through the peak voxel.

For the two-sphere study, a slab-averaged 1D profile along $x$ ($\pm 1$ voxel in $y$, $\pm 2$ voxels in $z$) was tested in each of the five realizations for distinct interior local maxima around $x=\pm 24\;\mathrm{mm}$ separated by an inter-sphere valley ($-16<x<+16\;\mathrm{mm}$), reporting the weak-peak-to-valley ratio mean, standard error (SE), and two-sided $95\%$ Student's $t$ confidence interval ($\mathrm{df}=4$). For the eight-sphere concentration series, reconstructed activity integrated within disjoint cylindrical ROIs ($R=30\;\mathrm{mm}$, $H=96\;\mathrm{mm}$, capturing full hyperboloid/PSF tails around each vial) was regressed against true activity via unweighted ordinary least squares (OLS) and $1/A_{\mathrm{true}}^2$-weighted least squares (WLS), alongside local spherical VOIs ($R=15\;\mathrm{mm}$).

In the NEMA torso and XCAT whole-body phantoms, compartment recovery coefficients were defined as $\mathrm{RC}_{\mathrm{mean}}=\bar{c}_{\mathrm{ROI}}/c_{\mathrm{true}}$ and $\mathrm{RC}_{\mathrm{max}}=c_{\max,\mathrm{ROI}}/c_{\mathrm{true}}$. Contrast recovery coefficients ($\mathrm{CRC}$) were evaluated as
\begin{equation}
\mathrm{CRC} = \frac{\bar{c}_{\mathrm{hot}}/\bar{c}_{\mathrm{bg}} - 1}{c_{\mathrm{hot,true}}/c_{\mathrm{bg,true}} - 1}
\label{eq:crc}
\end{equation}
for NEMA spheres ($c_{\mathrm{hot,true}}/c_{\mathrm{bg,true}}=10$), and as $\mathrm{CRC}_{\mathrm{lung}} = (\bar{c}_{\mathrm{lesion}} - \bar{c}_{\mathrm{shell}})/c_{\mathrm{lesion,true}}$ for XCAT lung metastases in cold lung parenchyma using a local $12 \le d \le 30\;\mathrm{mm}$ spherical lung shell for $\bar{c}_{\mathrm{shell}}$. In the 18-position count-transfer study, measured prompt counts $N_{\mathrm{meas}}$ were compared against forward-predicted counts $N_{\mathrm{pred}} = \hat{\kappa} T A_{\mathrm{true}}(R_{\mathrm{prim}} + R_{\mathrm{sc}}) + B$ via two-sided $95\%$ confidence intervals on $N_{\mathrm{meas}}/N_{\mathrm{pred}}$ propagating Poisson count variance and $\sigma_{\hat{\kappa}}$ against the $\pm 5\%$ equivalence interval $[0.95,1.05]$.

\section{Results}
\label{sec:results}

\subsection{Count-Response Calibration and Uniform-Cylinder Validation}
\label{subsec:res_calibration}

\begin{table*}[!htbp]
\caption{Summary of count-response calibration, held-out uniform water-cylinder validation ($4.0\;\mathrm{kBq/mL}$, $3.1416\;\mathrm{MBq}$, $T=600\;\mathrm{s}$), and eight-sphere activity linearity ($0.34\text{--}44.0\;\mathrm{kBq}$, $T=600\;\mathrm{s}$).}
\label{tab:calibration}
\begin{ruledtabular}
\begin{tabular}{lll}
Metric & Condition / ROI & Quantitative Result \\
\hline
Calibration factor $\hat{\kappa}$ & Cylinder ($N=986{,}517$, $B=1{,}015.3\pm 6.4$) & $0.1961 \pm 0.0002$ ($0.196138 \pm 0.000198$) \\
Calibration activity & $40\times 40\times 36$ grid vs.\ $3.1416\;\mathrm{MBq}$ & $3.1237\;\mathrm{MBq}$ (bias $-0.57\%$) \\
Held-out replicate~1 & Whole-image / spill-out ($>+8\;\mathrm{mm}$) & $3.1216\;\mathrm{MBq}$ (bias $-0.64\%$) / $3.92\%$ \\
Held-out replicate~2 & Whole-image / spill-out ($>+8\;\mathrm{mm}$) & $3.1227\;\mathrm{MBq}$ (bias $-0.60\%$) / $3.90\%$ \\
Interior uniformity & Core $R\le 40$, $\lvert z\rvert\le 40\;\mathrm{mm}$ (rep.\ 1 / 2) & $4.56\pm 0.70$ ($15.4\%$) / $4.56\pm 0.72\;\mathrm{kBq/mL}$ ($15.8\%$) \\
Unweighted OLS fit & Cylinders ($R=30\;\mathrm{mm}$, $H=96\;\mathrm{mm}$) & Slope $0.9844\pm 0.0067$, int.\ $-0.36\;\mathrm{kBq}$ ($R^2=0.9997$) \\
$1/A_{\mathrm{true}}^2$ WLS fit & Cylinders ($0.34\text{--}44.0\;\mathrm{kBq}$) & Slope $0.8634\pm 0.0950$, int.\ $-0.08\;\mathrm{kBq}$ ($R_w^2=0.9323$) \\
High-activity spheres & $5.50$, $11.0$, $22.0$, $44.0\;\mathrm{kBq}$ cylinders & $5.41$, $10.41$, $21.28$, $42.96\;\mathrm{kBq}$ ($-1.72\%$ to $-5.38\%$) \\
Spherical VOI fit & Spheres $R=15\;\mathrm{mm}$ ($14.08\;\mathrm{mL}$) & Slope $0.7581$, int.\ $-1.05\;\mathrm{kBq}$ ($R^2=0.9869$) \\
\end{tabular}
\end{ruledtabular}
\end{table*}

In the $600\;\mathrm{s}$ calibration scan of the uniform water cylinder ($4.0\;\mathrm{kBq/mL}$, $3.1416\;\mathrm{MBq}$ true activity), $2.37\times 10^8$ post-summation singles yielded $N=986{,}517$ support-selected prompt coincidences and $B=1{,}015.28\pm 6.37$ six-class delayed randoms ($0.103\%$ randoms fraction). Combining the unscaled forward primary rate ($8{,}001.24\;\mathrm{cps}$) and Klein--Nishina single-scatter rate ($372.98\;\mathrm{cps}$, corresponding to a $4.45\%$ model scatter fraction) via Eq.~\eqref{eq:kappa} yielded a calibration factor of $\hat{\kappa}=0.1961\pm 0.0002$ ($0.196138\pm 0.000198$; Table~\ref{tab:calibration}).

Applying this frozen $\hat{\kappa}$ to two independent held-out Monte Carlo replicates ($986{,}184$ and $986{,}373$ selected prompts) produced total reconstructed whole-FOV activities of $3.1216\;\mathrm{MBq}$ and $3.1227\;\mathrm{MBq}$, corresponding to whole-image relative biases of $-0.64\%$ and $-0.60\%$ without post-hoc scaling (Table~\ref{tab:calibration}). Residual PSF modeling confined activity spill-out beyond $+8\;\mathrm{mm}$ outside the cylinder boundary to $3.92\%$ ($0.1225\;\mathrm{MBq}$) and $3.90\%$ ($0.1217\;\mathrm{MBq}$), while the $10\;\mathrm{mm}$-eroded interior core ($R\le 40\;\mathrm{mm}$, $\lvert z\rvert\le 40\;\mathrm{mm}$) exhibited mean concentrations of $4.56\pm 0.70\;\mathrm{kBq/mL}$ ($\mathrm{CoV}=15.36\%$) and $4.56\pm 0.72\;\mathrm{kBq/mL}$ ($\mathrm{CoV}=15.82\%$).

\subsection{Detector Characterization, Sensitivity, and Point-Source Spatial Resolution}
\label{subsec:res_point}

\begin{figure*}[!htbp]
\centering
\includegraphics[width=\textwidth]{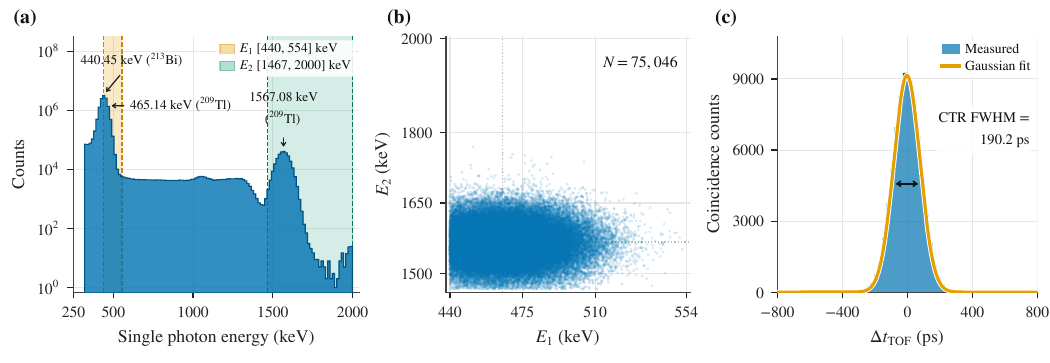}
\caption{Detector energy and timing characterization for a $5.80\;\mathrm{MBq}$ central $^{225}\mathrm{Ac}$ source ($T=15\;\mathrm{s}$). (a) Post-summation single-photon energy spectrum recorded across $[320,2000]\;\mathrm{keV}$ (logarithmic counts), illustrating the unpaired $^{213}\mathrm{Bi}$ $440.45\;\mathrm{keV}$ line at the lower edge of the low-energy gate $\mathcal{W}_1=[440,554]\;\mathrm{keV}$ (orange band) alongside the $^{209}\mathrm{Tl}$ cascade photopeaks at $465.14\;\mathrm{keV}$ and $1567.08\;\mathrm{keV}$ inside $\mathcal{W}_2=[1467,2000]\;\mathrm{keV}$ (green band). (b) Energy-ordered $(E_1,E_2)$ cascade coincidence locus ($N=75{,}046$ prompt pairs). (c) DOI-compensated time-of-flight residual ($\Delta t_{\mathrm{TOF}}$) distribution and Gaussian fit yielding $\mathrm{CTR\ FWHM}=190.2\;\mathrm{ps}$ ($190.17\;\mathrm{ps}$).}
\label{fig:detector}
\end{figure*}

Figure~\ref{fig:detector}(a) shows the post-summation single-photon energy spectrum from the $5.80\;\mathrm{MBq}$ central sphere ($15\;\mathrm{s}$ scan), resolving the $^{213}\mathrm{Bi}$ $440.45\;\mathrm{keV}$ photopeak alongside the $465.14$ and $1567.08\;\mathrm{keV}$ cascade photopeaks of $^{209}\mathrm{Tl}$ and their Compton continua. Energy-ordered dual-window gating isolated $N=75{,}046$ prompt cascade coincidences clustered around $(465.14,1567.08)\;\mathrm{keV}$ [Fig.~\ref{fig:detector}(b)], corresponding to a central coincidence sensitivity of $862.60\;\mathrm{cps/MBq}$---an absolute detection efficiency of $4.127\%$ per $^{209}\mathrm{Tl}$ $\beta^-$ decay ($4.272\%$ per emitted cascade photon pair; Table~\ref{tab:system}). Evaluating axial acceptance subsets on the same acquisition gave $94.38\;\mathrm{cps/MBq}$ ($8{,}211$ pairs) when restricting both crystal endpoints to the central $280\;\mathrm{mm}$ ($\lvert z_1\rvert,\lvert z_2\rvert\le 140\;\mathrm{mm}$) and $265.23\;\mathrm{cps/MBq}$ ($23{,}075$ pairs) within the central $520\;\mathrm{mm}$ ($\lvert z_1\rvert,\lvert z_2\rvert\le 260\;\mathrm{mm}$), confirming a $9.14\times$ full-bore sensitivity gain over the $280\;\mathrm{mm}$ sub-bore ($3.25\times$ over $520\;\mathrm{mm}$) and $2.29\times$ over an axial pair-difference cut $\lvert z_1-z_2\rvert\le 280\;\mathrm{mm}$ ($377.36\;\mathrm{cps/MBq}$), consistent with the $6.79\times$ analytical solid-angle ratio relative to a $30\;\mathrm{cm}$ ring enhanced by longer oblique LYSO chord stopping.

\begin{figure*}[!htbp]
\centering
\includegraphics[width=\textwidth]{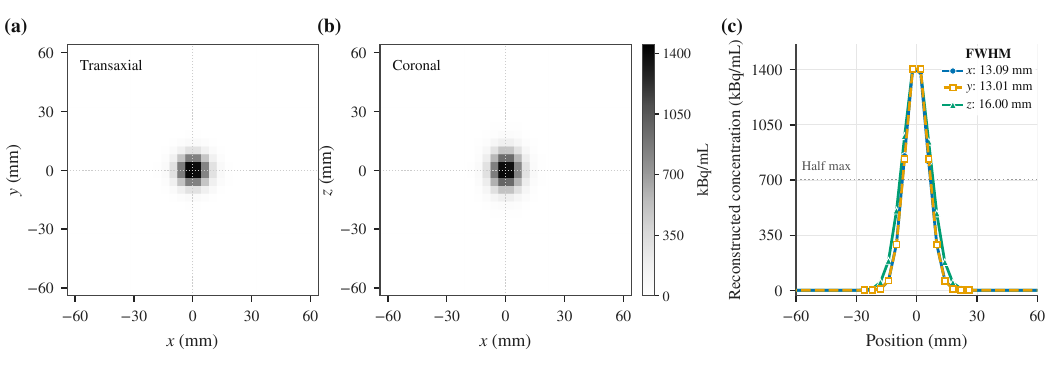}
\caption{Three-dimensional spatial resolution of a reconstructed $5.80\;\mathrm{MBq}$ central $^{225}\mathrm{Ac}$ sphere ($40\times 40\times 32$ grid, $4.0\;\mathrm{mm}$ isotropic voxels, $5\times 20$ PSF-coupled hyperboloid OSEM). (a) Transaxial ($z=0\;\mathrm{mm}$) and (b) coronal ($y=0\;\mathrm{mm}$) activity concentration slices sharing a $0\text{--}1400\;\mathrm{kBq/mL}$ grayscale. (c) Orthogonal 1D concentration profiles through the peak voxel along $x$ (blue), $y$ (orange), and $z$ (green), achieving $\mathrm{FWHM}_x=13.09\;\mathrm{mm}$, $\mathrm{FWHM}_y=13.01\;\mathrm{mm}$, and $\mathrm{FWHM}_z=16.00\;\mathrm{mm}$.}
\label{fig:resolution}
\end{figure*}

After conditional mean-DOI endpoint shifting ($\bar{d}_{465}=6.67\;\mathrm{mm}$, $\bar{d}_{1567}=8.11\;\mathrm{mm}$), the $\Delta t_{\mathrm{TOF}}$ residual distribution [Fig.~\ref{fig:detector}(c)] followed a clean Gaussian profile with $\mathrm{CTR\ FWHM}=190.17\;\mathrm{ps}$ ($\sigma=80.76\;\mathrm{ps}$, centroid $\mu=-2.85\;\mathrm{ps}$). Reconstructing the $74{,}292$ support-selected coincidences ($133.08\pm 2.31$ delayed randoms) yielded an isotropic transaxial spot and mildly elongated axial profile (Fig.~\ref{fig:resolution}), with $\mathrm{FWHM}_x=13.09\;\mathrm{mm}$, $\mathrm{FWHM}_y=13.01\;\mathrm{mm}$, and $\mathrm{FWHM}_z=16.00\;\mathrm{mm}$, and an integrated whole-grid activity of $5.45\;\mathrm{MBq}$ ($-5.95\%$ relative to $5.80\;\mathrm{MBq}$).

\subsection{Two-Sphere Resolvability at 48 mm Separation}
\label{subsec:res_twosphere}

In the two-sphere resolution test ($8.8\;\mathrm{kBq}$ and $2.2\;\mathrm{kBq}$ spheres separated by $48.0\;\mathrm{mm}$, $1800\;\mathrm{s}$ scan), the five independent Monte Carlo realizations recorded $17{,}187\pm 85$ support-selected coincidences per run with negligible randoms ($0.08\pm 0.10$ counts). All five realizations ($5/5$) satisfied strict two-peak resolvability, consistently localizing both the $8.8\;\mathrm{kBq}$ and $2.2\;\mathrm{kBq}$ spheres as distinct interior maxima separated by a deep inter-sphere valley ($0.024\pm 0.004\;\mathrm{kBq/mL}$). Across the five realizations, peak concentrations averaged $1.13\pm 0.04\;\mathrm{kBq/mL}$ (strong sphere) and $0.175\pm 0.016\;\mathrm{kBq/mL}$ (weak sphere, prominence $+0.151\pm 0.019\;\mathrm{kBq/mL}$), yielding a strong-peak-to-valley ratio of $49.01\pm 9.31$ (SD) and a weak-peak-to-valley ratio of $7.65\pm 0.85$ ($\text{mean}\pm\text{SE}$), whose two-sided $95\%$ Student's $t$ confidence interval $[5.28,10.02]$ lies well above unity.

\begin{figure}[!htbp]
\centering
\includegraphics[width=\columnwidth]{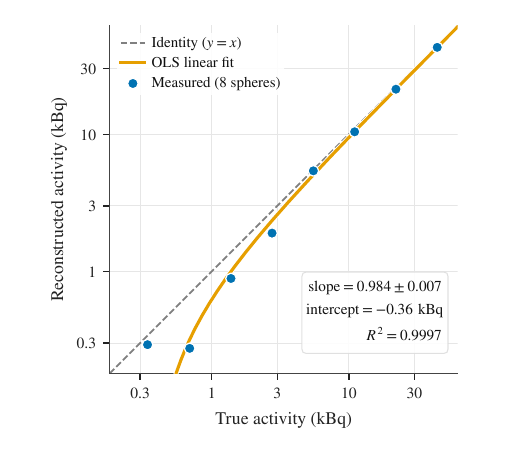}
\caption{Dynamic-range activity linearity across the eight-sphere $^{225}\mathrm{Ac}$ concentration series ($0.34\text{--}44.0\;\mathrm{kBq}$, $T=600\;\mathrm{s}$) evaluated in disjoint cylindrical ROIs ($R=30\;\mathrm{mm}$, $H=96\;\mathrm{mm}$). Blue circles denote reconstructed activities, the orange solid curve shows the unweighted OLS linear fit ($\text{slope}=0.984\pm 0.007$, $\text{intercept}=-0.36\;\mathrm{kBq}$, $R^2=0.9997$), and the dashed gray line indicates identity ($y=x$).}
\label{fig:linearity}
\end{figure}

\subsection{Dynamic-Range Concentration Linearity}
\label{subsec:res_linearity}

Across the eight-sphere concentration series ($0.34\text{--}44.0\;\mathrm{kBq}$ in $600\;\mathrm{s}$, $46{,}288$ selected coincidences, $1.36\pm 0.24$ delayed randoms), reconstructed activity integrated over disjoint cylindrical ROIs ($R=30\;\mathrm{mm}$, $H=96\;\mathrm{mm}$, $274.9\;\mathrm{mL}$) tracked true activity linearly over two orders of magnitude (Fig.~\ref{fig:linearity}, Table~\ref{tab:calibration}), yielding an unweighted OLS slope of $0.9844\pm 0.0067$, an intercept of $-0.3603\pm 0.1211\;\mathrm{kBq}$, and $R^2=0.9997$. For the four spheres at $\ge 5.50\;\mathrm{kBq}$ ($5.50\text{--}44.00\;\mathrm{kBq}$), individual relative biases remained within $-1.72\%$ to $-5.38\%$. Inverse-square ($1/A_{\mathrm{true}}^2$) WLS emphasizing the sub-kilobecquerel end yielded a slope of $0.8634\pm 0.0950$ ($R_w^2=0.9323$), reflecting expected multiplicative OSEM negative bias when fewer than $3\;\mathrm{kBq}$ ($\sim 9\text{--}73$ true coincidences per subset across $M=20$ subsets) are dispersed over wide 3D hyperbolic shells. Restricting integration to compact $R=15\;\mathrm{mm}$ ($14.08\;\mathrm{mL}$) spherical VOIs preserved linearity ($R^2=0.9869$) with a partial-volume-attenuated slope of $0.7581$.

\subsection{Modified NEMA Water Torso Phantom}
\label{subsec:res_nema}

In the $51.70\;\mathrm{MBq}$ modified NEMA torso phantom ($600\;\mathrm{s}$ scan), $2.90\times 10^9$ post-summation singles generated $7{,}852{,}374$ support-selected prompt coincidences and $174{,}498.3\pm 83.5$ six-class delayed randoms ($2.22\%$ randoms fraction, dominated by in-window $^{213}\mathrm{Bi}$ $440.45\;\mathrm{keV}$ singles). Joint six-class delayed randoms and Klein--Nishina single-scatter modeling yielded an eroded warm-torso background concentration of $3.75\pm 1.22\;\mathrm{kBq/mL}$ versus the $4.00\;\mathrm{kBq/mL}$ ground truth, corresponding to a background relative bias of $-6.17\%$ ($\mathrm{CoV}=32.57\%$; Table~\ref{tab:nema}). Hot spheres of $28$, $37$, and $60\;\mathrm{mm}$ inner diameter ($40.0\;\mathrm{kBq/mL}$) achieved $\mathrm{RC}_{\mathrm{mean}}$ values of $17.49\%$, $26.42\%$, and $64.11\%$ and $\mathrm{CRC}_{\mathrm{mean}}$ values of $9.60\%$, $20.18\%$, and $64.80\%$, respectively, with unregularized PSF edge enhancement producing $\mathrm{RC}_{\mathrm{max}}=154.15\%$ ($\mathrm{CRC}_{\mathrm{max}}=171.43\%$) on the $60\;\mathrm{mm}$ sphere.

\begin{table}[!htbp]
\caption{Quantitative recovery and background accuracy in the modified NEMA water torso phantom ($51.70\;\mathrm{MBq}$ total activity, $40.0\;\mathrm{kBq/mL}$ spheres in $4.0\;\mathrm{kBq/mL}$ background, $T=600\;\mathrm{s}$). Mean concentrations are in $\mathrm{kBq/mL}$ and volumes in $\mathrm{mL}$.}
\label{tab:nema}
\begin{ruledtabular}
\begin{tabular}{lccccc}
Region & Vol. & Mean & $\mathrm{RC}_{\mathrm{mean}}$ & $\mathrm{RC}_{\mathrm{max}}$ & $\mathrm{CRC}$ \\
\hline
$28\;\mathrm{mm}$ sphere & $11.5$ & $6.99$ & $17.49\%$ & $21.31\%$ & $9.60\%$ \\
$37\;\mathrm{mm}$ sphere & $26.5$ & $10.57$ & $26.42\%$ & $33.83\%$ & $20.18\%$ \\
$60\;\mathrm{mm}$ sphere & $113.1$ & $25.64$ & $64.11\%$ & $154.15\%$ & $64.80\%$ \\
Torso bg.\footnote{Eroded $10\;\mathrm{mm}$ guard ($95{,}522$ voxels): $3.75\pm 1.22\;\mathrm{kBq/mL}$ (relative bias $-6.17\%$, voxelwise $\mathrm{CoV}=32.57\%$).} & $8704$ & $3.75$ & --- & --- & --- \\
\end{tabular}
\end{ruledtabular}
\end{table}

\begin{figure*}[!htbp]
\centering
\includegraphics[width=\textwidth]{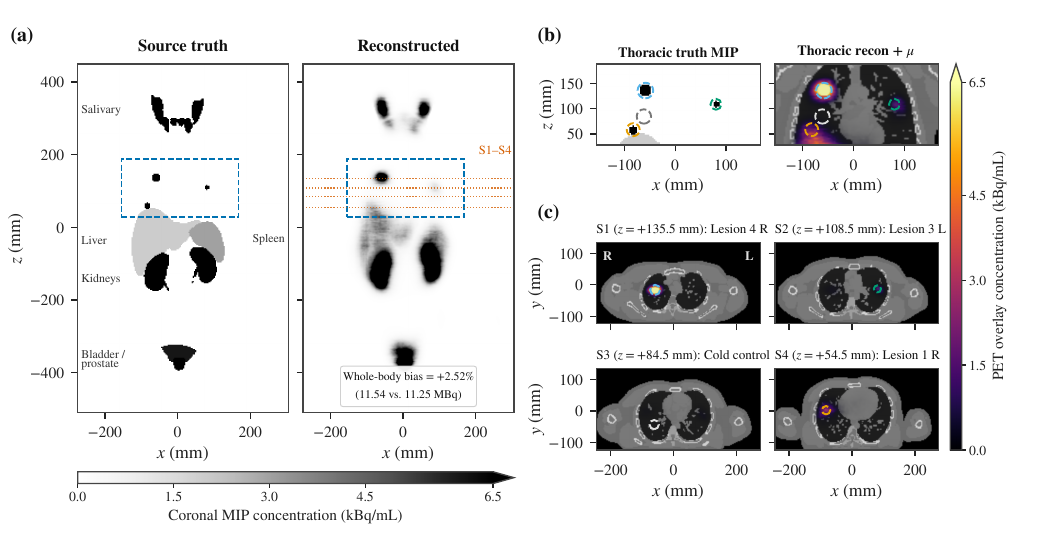}
\caption{Quantitative whole-body $^{225}\mathrm{Ac}$ TOF-CGI of the anthropomorphic 17-material XCAT 24-h PSMA phantom ($11.25\;\mathrm{MBq}$ total activity, $T=600\;\mathrm{s}$, $223\times 90\times 411$ grid at $3.0\;\mathrm{mm}$ isotropic voxels). (a) Coronal maximum-intensity projections (MIPs) of ground-truth source concentration (left) and $5\times 20$ hyperboloid OSEM reconstruction (right) on a shared $0\text{--}6.5\;\mathrm{kBq/mL}$ scale, achieving $+2.52\%$ whole-body activity bias ($11.54$ vs.\ $11.25\;\mathrm{MBq}$). (b) Magnified thoracic coronal truth MIP and reconstructed PET overlaid on $\mu_{465.1}$ anatomy within the dashed box of panel~(a). (c) Thoracic transaxial PET+$\mu_{465.1}$ fusion slices S1--S4 at axial levels marked in panel~(a), illustrating active lung metastases Lesion~4~R ($5.48\;\mathrm{mL}$), Lesion~3~L ($1.00\;\mathrm{mL}$), and Lesion~1~R ($2.46\;\mathrm{mL}$) alongside the zero-activity Cold control VOI ($3.97\;\mathrm{mL}$).}
\label{fig:xcat}
\end{figure*}

\begin{table*}[!htbp]
\caption{Organ, metastatic lesion, and cold-background quantification in the anthropomorphic XCAT whole-body PSMA phantom ($11.25\;\mathrm{MBq}$, $T=600\;\mathrm{s}$, $100$ OSEM updates). Concentrations (True, Mean, Max) are in $\mathrm{kBq/mL}$, volumes in $\mathrm{mL}$, equivalent sphere diameters $d_{\mathrm{eff}}=(6V/\pi)^{1/3}$ in $\mathrm{mm}$, reconstructed activities in $\mathrm{kBq}$, and mean sensitivities $S_j=\hat{\kappa}s_j$ in $\mathrm{cps/MBq}$.}
\label{tab:xcat}
\begin{ruledtabular}
\begin{tabular}{llcccccccccc}
Compartment & Role & Vol. & $d_{\mathrm{eff}}$ & True & Mean & Max & Act. & $\mathrm{RC}_{\mathrm{mean}}$ & $\mathrm{RC}_{\mathrm{max}}$ & $\mathrm{CRC}_{\mathrm{lung}}$ & $S_j$ \\
\hline
Liver & Organ & $1773.8$ & $150.2$ & $2.00$ & $1.62$ & $10.08$ & $2869.0$ & $80.87\%$ & $503.9\%$ & --- & $92.8$ \\
Kidneys & Organ & $352.0$ & $87.6$ & $12.00$ & $8.41$ & $24.49$ & $2961.5$ & $70.11\%$ & $204.1\%$ & --- & $81.9$ \\
Urinary bladder & Organ & $189.6$ & $71.3$ & $6.00$ & $4.44$ & $16.10$ & $841.1$ & $73.95\%$ & $268.3\%$ & --- & $66.8$ \\
Spleen & Organ & $180.0$ & $70.1$ & $3.00$ & $2.22$ & $11.34$ & $399.5$ & $73.97\%$ & $378.1\%$ & --- & $103.7$ \\
Salivary glands & Organ & $110.1$ & $59.5$ & $9.00$ & $4.08$ & $15.68$ & $448.8$ & $45.29\%$ & $174.3\%$ & --- & $216.7$ \\
Prostate & Target & $19.0$ & $33.1$ & $24.00$ & $11.28$ & $23.54$ & $214.7$ & $47.01\%$ & $98.06\%$ & --- & $58.5$ \\
Lesion 4 R & Lung met. & $5.48$ & $21.9$ & $40.00$ & $9.66$ & $17.53$ & $53.0$ & $24.15\%$ & $43.83\%$ & $21.00\%$ & $137.4$ \\
Lesion 1 R & Lung met. & $2.46$ & $16.7$ & $40.00$ & $2.01$ & $3.82$ & $4.9$ & $5.02\%$ & $9.54\%$ & $3.33\%$ & $131.5$ \\
Lesion 3 L & Lung met. & $1.00$ & $12.4$ & $40.00$ & $1.11$ & $1.45$ & $1.1$ & $2.78\%$ & $3.62\%$ & $2.17\%$ & $146.1$ \\
Cold control & Control & $3.97$ & $19.6$ & $0.00$ & $0.036$ & $0.057$ & $0.145$ & --- & --- & --- & $148.0$ \\
Normal lung & Cold lung & $2730.0$ & $173.4$ & $0.00$ & $0.130$ & $11.40$ & $355.3$ & --- & --- & --- & $142.5$ \\
Cold anatomy & Non-source & $64412$ & $497.3$ & $0.00$ & $0.057$ & $23.52$ & $3672.9$ & --- & --- & --- & $153.0$ \\
\end{tabular}
\end{ruledtabular}
\end{table*}

\subsection{Anthropomorphic XCAT Whole-Body PSMA Phantom}
\label{subsec:res_xcat}

In the $600\;\mathrm{s}$ acquisition of the $11.2548\;\mathrm{MBq}$ XCAT whole-body PSMA phantom ($4.58\times 10^8$ singles), $783{,}713$ prompt coincidences passed active-contour hyperboloid support selection alongside $6{,}142.8\pm 15.7$ six-class delayed randoms ($0.78\%$ randoms fraction) and $95{,}832$ forward-predicted Klein--Nishina single-scatter counts. Mean calibrated compartment sensitivities $S_j=\hat{\kappa}s_j$ ranged from $58.47\;\mathrm{cps/MBq}$ in the deep pelvic prostate and $81.93\;\mathrm{cps/MBq}$ in the kidneys to $131.5\text{--}146.1\;\mathrm{cps/MBq}$ in low-density lung parenchyma and $216.73\;\mathrm{cps/MBq}$ in the superficial salivary glands (Table~\ref{tab:xcat}).

Whole-body coronal MIPs and thoracic fusion slices demonstrate clear anatomical delineation of the salivary glands, liver, spleen, kidneys, urinary bladder, prostate primary target, and thoracic metastases (Fig.~\ref{fig:xcat}). Integrating across the entire $8.25\times 10^6$-voxel volume yielded $11.5386\;\mathrm{MBq}$ versus $11.2548\;\mathrm{MBq}$ ground truth, achieving a whole-body activity bias of $+2.52\%$ (and $-0.95\%$ relative to the $11.6488\;\mathrm{MBq}$ forward primary-equivalent count budget). Of the reconstructed activity, $67.55\%$ ($7.79\;\mathrm{MBq}$) remained confined within true source masks, $31.83\%$ ($3.67\;\mathrm{MBq}$, corresponding to a mean concentration of only $0.057\;\mathrm{kBq/mL}$) resided in surrounding cold tissue via finite-resolution spill-out, and $0.62\%$ ($72.1\;\mathrm{kBq}$) lay in the $+6\;\mathrm{mm}$ outer skin rim. Large parenchymal organs achieved high mean recovery ($\mathrm{RC}_{\mathrm{mean}}=80.87\%$ in liver, $73.97\%$ in spleen, $73.95\%$ in bladder, and $70.11\%$ in kidneys), while smaller or elongated structures yielded $\mathrm{RC}_{\mathrm{mean}}=47.01\%$ ($\mathrm{RC}_{\mathrm{max}}=98.06\%$) in the $19.04\;\mathrm{mL}$ prostate and $45.29\%$ in the thin salivary glands (Table~\ref{tab:xcat}). Across OSEM iterations $1\to 5$, all three active lung metastases rose monotonically---reaching $\mathrm{RC}_{\mathrm{mean}}=24.15\%$ ($\mathrm{RC}_{\mathrm{max}}=43.83\%$, $\mathrm{CRC}_{\mathrm{lung}}=21.00\%$) in Lesion~4~R ($5.48\;\mathrm{mL}$), $5.02\%$ ($\mathrm{RC}_{\mathrm{max}}=9.54\%$) in juxta-hepatic Lesion~1~R ($2.46\;\mathrm{mL}$), and $2.78\%$ ($4.55\times$ local lung background) in $1.00\;\mathrm{mL}$ Lesion~3~L---whereas spill-in within the unmasked zero-activity Cold control VOI ($3.97\;\mathrm{mL}$) decreased monotonically from $0.239$ to $0.036\;\mathrm{kBq/mL}$ ($0.145\;\mathrm{kBq}$ total).

\subsection{Spatially Resolved Point-Source Count-Transfer Validation}
\label{subsec:res_transfer}

Across all $18$ off-center point-source configurations ($x\in\{0,100,200\}\;\mathrm{mm}\times z\in\{0,300,600\}\;\mathrm{mm}$ in air and in the $20\;\mathrm{cm}$ water cylinder), every measured-to-predicted count ratio $N_{\mathrm{meas}}/N_{\mathrm{pred}}$ had its full two-sided $95\%$ confidence interval strictly inside $[0.95,1.05]$ ($18/18$ positions). In air, $N_{\mathrm{meas}}/N_{\mathrm{pred}}$ spanned $0.9914\text{--}0.9925$ at $x=0\;\mathrm{mm}$, $1.0027\text{--}1.0038$ at $x=100\;\mathrm{mm}$, and $1.0250\text{--}1.0311$ at $x=200\;\mathrm{mm}$ (narrowest $95\%$ bounds $[0.9884,1.0342]$), exhibiting $<0.62\%$ axial drift across $600\;\mathrm{mm}$ from isocenter. In $20\;\mathrm{cm}$ water---where parameter-free Klein--Nishina single scatter accounted for $12.44\%\text{--}13.11\%$ of predicted coincidences---$N_{\mathrm{meas}}/N_{\mathrm{pred}}$ spanned $1.0055\text{--}1.0105$ at $x=0\;\mathrm{mm}$, $1.0182\text{--}1.0212$ at $x=100\;\mathrm{mm}$, and $1.0449\text{--}1.0461$ at $x=200\;\mathrm{mm}$ ($95\%$ bounds $[1.0025,1.0491]$). Pointwise water-to-air ratios averaged $1.016\pm 0.002$ across all nine spatial coordinates, confirming consistent 3D solid-angle, oblique crystal stopping, dual-energy attenuation, and single-scatter modeling across $1200\;\mathrm{mm}$ of the LAFOV bore.

\section{Discussion}
\label{sec:discussion}

\subsection{Sensitivity Scaling on High-TOF LAFOV Architectures}
\label{subsec:disc_sensitivity}

The central finding of this simulation study is that combining a $148.2\;\mathrm{cm}$ LAFOV total-body PET geometry with $576$-crystal block-summation readout elevates $^{225}\mathrm{Ac}$ TOF-CGI central coincidence sensitivity to $862.60\;\mathrm{cps/MBq}$ ($4.127\%$ per $^{209}\mathrm{Tl}$ decay)---more than an order of magnitude above the $76.6\;\mathrm{cps/MBq}$ measured on a $26.3\;\mathrm{cm}$ SAFOV clinical PET scanner~\cite{Caravaca2026JNM} and roughly $20\text{--}40\times$ higher than mechanically collimated $^{225}\mathrm{Ac}$ SPECT/CT~\cite{Benabdallah2021Theranostics}. Within our fixed detector model, expanding axial acceptance from the central $28\;\mathrm{cm}$ sub-bore to the full $148.2\;\mathrm{cm}$ bore alone provides a $9.14\times$ sensitivity gain, exceeding the $6.79\times$ analytical 2D-chord quadratic solid-angle ratio ($\propto\Omega_1\Omega_2$) because oblique cross-unit photons traverse longer effective chord lengths in the $18.10\;\mathrm{mm}$ LYSO ring, boosting $1567.08\;\mathrm{keV}$ stopping efficiency. Intra-block summation above a $50\;\mathrm{keV}$ crystal trigger contributes an additional $2.65\times$ efficiency factor by recovering multi-crystal Compton-to-photoelectric showers that would otherwise be rejected below the $1467\;\mathrm{keV}$ photopeak gate. Equally important, sub-$200\;\mathrm{ps}$ timing ($\mathrm{CTR}=190.17\;\mathrm{ps}$ after conditional mean-DOI compensation) restricts each hyperboloid shell to a spatial FWHM of $\sim 28.5\;\mathrm{mm}$ along the inter-focal vector, preventing long cross-unit coincidences from degrading axial localization ($\mathrm{FWHM}_z=16.00\;\mathrm{mm}$ versus $13.09\;\mathrm{mm}$ transaxially).

\subsection{Quantitative Accuracy, Physical Corrections, and Resolution Scale}
\label{subsec:disc_quantification}

Across diverse source geometries, the activity-space 3D rotational-hyperboloid OSEM framework achieved $<1\%$ whole-image closure on held-out water cylinders ($-0.64\%$ and $-0.60\%$), $R^2=0.9997$ dynamic-range linearity, $18/18$ off-center count-transfer equivalence in air and $20\;\mathrm{cm}$ water (water-to-air residual $1.016\pm 0.002$, attributable to unmodeled higher-order multiple Compton scatter), and $+2.52\%$ whole-body activity accuracy in the heterogeneous 17-material XCAT PSMA phantom ($11.54$ vs.\ $11.25\;\mathrm{MBq}$). Incorporating six-class axial unit-pair delayed randoms and parameter-free Klein--Nishina single scatter additively in the OSEM denominator [Eq.~\eqref{eq:osem}] eliminated scatter-induced whole-body positive bias without the zero-clipping or noise amplification associated with low-count energy-window subtraction~\cite{Liubchenko2025EJNMMIPhys}. Paired verification comparing exact $E2\text{--}E2$ angular correlation [Eq.~\eqref{eq:ang_corr}] against an isotropic assumption confirmed $<0.35\%$ impact on total reconstructed activity alongside a $+4.0\%$ pre-PSF axial width shift.

At the compartment level, large organs relevant to $^{225}\mathrm{Ac}$ radiation dosimetry---liver, spleen, bladder, and kidneys---recovered $70.1\%\text{--}80.9\%$ of true mean concentration, while the $19.04\;\mathrm{mL}$ prostate target reached $\mathrm{RC}_{\mathrm{max}}=98.06\%$ ($\mathrm{RC}_{\mathrm{mean}}=47.01\%$). Consistent with the $\sim 13\text{--}16\;\mathrm{mm}$ point-source resolution of hyperboloid localization, structures smaller than $\sim 2\times\mathrm{FWHM}$---such as thin salivary glands and $1.00\text{--}5.48\;\mathrm{mL}$ lung metastases---exhibit substantial partial-volume dilution, and focal sources below $3\;\mathrm{kBq}$ experience downward bias under $20$-subset OSEM due to sparse per-subset shell counts ($\lesssim 1$ count per active voxel per update), where fewer subsets ($M\le 4$ or MLEM) are preferable.

\subsection{Relationship to Standard PET Reconstruction and Daughter Dosimetry}
\label{subsec:disc_comparison}

Our findings complement and resolve the negative clinical-setting result of Mercolli \textit{et al.}~\cite{Mercolli2026arXiv}, who demonstrated that standard $511\;\mathrm{keV}$ LOR PET reconstruction on a LAFOV scanner fails to visualize $^{225}\mathrm{Ac}$ NEMA spheres because $1567\;\mathrm{keV}$ pair-production positrons annihilate non-locally throughout the attenuating medium. By gating specifically on the $(465.14,1567.08)\;\mathrm{keV}$ photopeak pair and reconstructing on 3D rotational hyperboloids rather than straight LORs, every primary coincidence originates directly at the nuclear $^{209}\mathrm{Tl}\to{}^{209}\mathrm{Pb}^*$ vertex. Furthermore, because $^{209}\mathrm{Tl}$ sits immediately downstream of $^{213}\mathrm{Bi}$ ($T_{1/2}=2.16\;\mathrm{min}$), quantitative $^{225}\mathrm{Ac}$ TOF-CGI directly maps the terminal $\alpha$-emitting decay stage ($^{213}\mathrm{Bi}/^{213}\mathrm{Po}$), offering a noninvasive window into recoil-driven daughter redistribution in dose-limiting kidneys and salivary glands~\cite{Liubchenko2024EJNMMI,Wurzer2025JNM}.

\subsection{Future Work}
\label{subsec:disc_future}

Two main directions will extend this feasibility framework toward clinical translation. First, replacing unregularized PSF-OSEM---which exhibits expected Gibbs edge overshoot on large targets ($\mathrm{RC}_{\mathrm{max}}=154.15\%$ on the $60\;\mathrm{mm}$ NEMA sphere) and voxelwise noise in low-count backgrounds---with penalized-likelihood or CT/MR-guided anatomically regularized hyperboloid reconstruction will suppress noise, mitigate low-count subset bias, and improve recovery in sub-$5\;\mathrm{mL}$ metastases and salivary glands. Second, extending the forward physics to include higher-order multiple-Compton scatter, continuous $\beta^-$ bremsstrahlung, intrinsic $^{176}\mathrm{Lu}$ LYSO background, containment-conditioned multi-step DOI, and joint $(E_{1,\min},E_{2,\min})$ energy-window optimization, followed by experimental phantom measurements on wide-dynamic-range LAFOV total-body PET/CT hardware, will establish end-to-end physical validation under clinical $^{225}\mathrm{Ac}$-TAT conditions.

\section{Conclusion}
\label{sec:conclusion}

We have developed and validated in Monte Carlo simulation an end-to-end quantitative 3D rotational-hyperboloid list-mode OSEM reconstruction framework for $^{225}\mathrm{Ac}$/$^{209}\mathrm{Tl}$ TOF-CGI on a $148.2\;\mathrm{cm}$ LAFOV total-body PET architecture. Leveraging quadratic solid-angle scaling, $50\;\mathrm{keV}$-triggered $576$-crystal block summation, $190\;\mathrm{ps}$ DOI-compensated TOF localization, complete dual-energy attenuation, six-class delayed randoms, and Klein--Nishina single-scatter corrections on a dual-GPU Triton engine, the proposed approach achieves an order-of-magnitude sensitivity increase ($862.60\;\mathrm{cps/MBq}$) over standard-FOV clinical PET and delivers accurate whole-body ($+2.52\%$ bias) and organ-level activity quantification across clinically relevant $^{225}\mathrm{Ac}$ phantom distributions.

\section*{Data and Code Availability}

The OpenGATE~10 simulation modules, dual-GPU Triton 3D rotational-hyperboloid OSEM reconstruction engine, phantom specifications, and quantitative summary artifacts supporting this study are available at \url{https://github.com/MengXiangxi/Ac225-LAFOV-TOFCGI}.

\begin{acknowledgments}
The authors thank Zhiyi Zhou from College of Chemistry, Sichuan University for his assistance with agent-based methodology.
\end{acknowledgments}

\bibliography{references}

\end{document}